\documentclass[conference,10pt]{IEEEtran}
\IEEEoverridecommandlockouts

\usepackage[utf8]{inputenc}
\usepackage{microtype}
\usepackage[colorlinks=true,urlcolor=blue,citecolor=blue,linkcolor=blue,hypertexnames=false]{hyperref}
\usepackage{cite}
\usepackage{balance}
\usepackage{amsmath,amssymb,amsfonts}
\usepackage{algorithm}
\usepackage{float}
\usepackage[noend]{algpseudocode}
\usepackage{booktabs}
\usepackage{graphicx,xcolor}
\usepackage{textcomp}
\usepackage{tikz}
\usetikzlibrary{arrows.meta,decorations.pathreplacing,fit,positioning}

\title{A Framework for Composing Pebbling Strategies in Clean-Ancilla Reversible Synthesis}
\author{\IEEEauthorblockN{Kento Ueda}
\IEEEauthorblockA{IBM Research\\
Email: Kento.Ueda@ibm.com}}

\begin{document}
\maketitle

\begin{abstract}
Clean reversible synthesis trades qubit usage against recomputation. Different pebbling strategies offer different resource trade-offs, while
the topological order of an XOR--AND graph (XAG) affects the scheduling boundaries at which these strategies can be applied. We introduce Pebbling Strategy Composition (PSC), which
partitions a fixed XOR--AND graph into intervals and assigns Bennett,
divide-and-conquer, or eager cleanup to each interval. A fixed-budget dynamic
program accounts for retained frontier values and the distinct scratch peaks
of forward execution and cleanup. It returns a minimum-Toffoli-count plan within a
deterministically generated laminar interval family under a total-qubit
cap. 
Across eleven ISCAS85 and thirteen EPFL instances
and 253 sampled total-qubit caps, PSC achieves lower
Toffoli counts than the best feasible whole-network
realization among Bennett, divide-and-conquer,
and eager cleanup at 174 of the 225 jointly
feasible caps, ties at the remaining 51, and
is the only feasible method at 28 additional caps.

\end{abstract}


\section{Introduction}
Many arithmetic and cryptographic subroutines used in quantum algorithms require coherent evaluation of classical Boolean functions\cite{haner2018optimizing,roetteler2017quantum,gidney2021factor,soeken2018lut,meuli2019reversible,meuli2019role}. A clean reversible implementation must preserve its inputs, XOR the specified function into an output register, and return all work ancillas to zero\cite{bennett1973logical,meuli2019role,paradis2021unqomp}.

\[
  |x\rangle|y\rangle|0\cdots0\rangle
  \longmapsto
  |x\rangle|y\oplus f(x)\rangle|0\cdots0\rangle.
\]

Keeping intermediate values available can avoid recomputation but increases the number of simultaneously allocated qubits. Releasing them earlier can reduce this storage requirement, provided that their dependencies remain available for uncomputation and values needed again may have to be recomputed. This creates a trade-off between the peak qubit count and the Toffoli count in clean reversible synthesis\cite{bennett1989time,knill1995analysis,buhrman2001time,parent2015reversible,meuli2019reversible,ding2020square,paradis2024reqomp}.

The problem of deciding when intermediate values are computed, retained, and removed is naturally expressed as a reversible pebble game on the computation DAG\cite{bennett1989time,parent2015reversible,meuli2019reversible}.

However, for general DAGs deciding whether a given number of pebbles suffices is PSPACE-complete, and reversible pebbling space is PSPACE-hard to approximate within any additive constant\cite{chan2015hardness}.

Directly searching for an optimal schedule is therefore impractical on large Boolean networks. Existing flows use SAT on restricted instances or structured and heuristic schedulers on larger ones\cite{meuli2019reversible,meuli2020ros,zhang2025divide}.

Existing synthesis strategies make different choices within this trade-off. A compute--uncompute construction retains a computation history and then reverses it, while eager cleanup removes intermediate values as soon as
safe uncomputation permits \cite{bennett1973logical,bennett1989time,knill1995analysis,parent2015reversible}.
Divide-and-conquer uses checkpoint sets to organize recomputation and may itself switch to eager cleanup on subproblems \cite{zhang2025divide}.
The resource costs of these strategies depend on the structure of the computation and the available total-qubit cap. Applying one stand-alone strategy to the entire network can therefore limit the trade-offs. The topological order also affects which intermediate values cross scheduling boundaries, influencing how the network is decomposed and the cost of realizing each part.

We address these choices through Pebbling Strategy Composition (PSC), which generates interval-based synthesis candidates for two deterministic topological orders
and selects a combination of local pebbling strategies under a common total-qubit cap. Across 24 benchmark XAGs and 253 sampled
total-qubit caps, PSC achieves lower Toffoli
counts than the best feasible whole-network
strategy among Bennett, D\&C, and eager cleanup
at 174 of the 225 jointly feasible caps,
ties at 51, and is the only feasible method
at 28 additional caps.

Its contributions are:

\begin{enumerate}
  \item A two-level PSC framework.  It generates a fixed portfolio of ordered XAGs, constructs an independent PSC candidate set for each order, and selects the best feasible plan at the requested total-qubit cap.

  \item A deterministic per-order candidate construction based on one-AND atomization, a frontier-balanced laminar interval family, and a common resource signature for local Bennett, D\&C, and eager cleanup realizations.

  \item A fixed-budget dynamic program that selects an interval cover and local realizations while accounting for retained frontier values and
  forward and cleanup scratch peaks.

  \item An evaluation on 24 ISCAS85 and EPFL benchmarks, comparing PSC with whole-network Bennett, D\&C, and eager cleanup under the same total-qubit caps.
\end{enumerate}

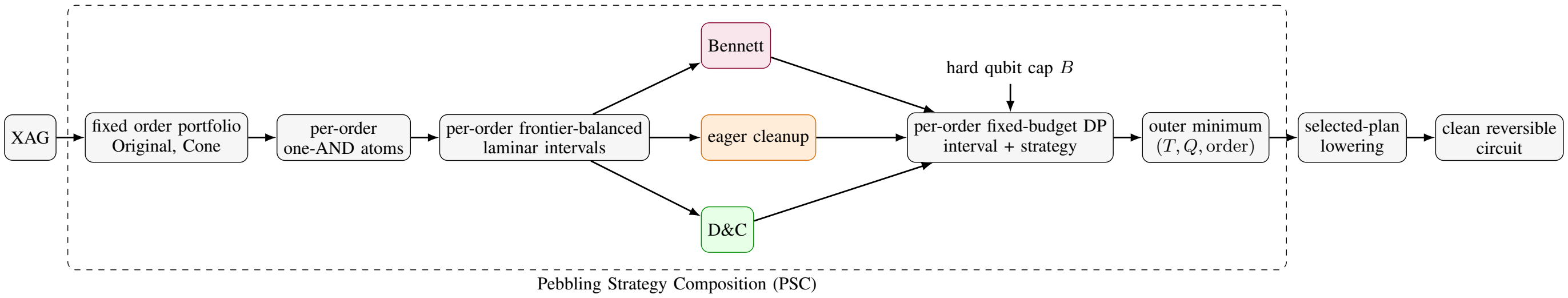
\begin{figure*}[tb]
  \centering
  \resizebox{\textwidth}{!}{\begin{tikzpicture}[
  font=\small,
  box/.style={draw,rounded corners,minimum height=8mm,align=center,fill=gray!7},
  bennett/.style={box,fill=purple!10,draw=purple!70!black},
  dnc/.style={box,fill=green!10,draw=green!55!black},
  eager/.style={box,fill=orange!15,draw=orange!85!black},
  arrow/.style={-{Latex[length=2mm]},thick}
]
\node[box] (xag) {XAG};
\node[box,right=5mm of xag] (orders) {fixed order portfolio\\Original, Cone};
\node[box,right=5mm of orders] (atoms) {per-order\\one-AND atoms};
\node[box,right=5mm of atoms] (family) {per-order frontier-balanced\\laminar intervals};
\node[bennett,above right=8mm and 9mm of family] (bennett) {Bennett};
\node[eager,right=9mm of family] (eager) {eager cleanup};
\node[dnc,below right=8mm and 9mm of family] (dnc) {D\&C};
\node[box,right=16mm of eager,minimum width=25mm] (dp) {per-order fixed-budget DP\\interval + strategy};
\node[box,right=5mm of dp] (select) {outer minimum\\$(T,Q,\mathrm{order})$};
\node[box,right=5mm of select] (emit) {selected-plan\\lowering};
\node[box,right=5mm of emit] (circuit) {clean reversible\\circuit};
\node[above=5mm of dp] (budget) {hard qubit cap $B$};
\draw[arrow] (xag)--(orders);
\draw[arrow] (orders)--(atoms);
\draw[arrow] (atoms)--(family);
\draw[arrow] (family)--(bennett);
\draw[arrow] (family)--(eager);
\draw[arrow] (family)--(dnc);
\draw[arrow] (bennett)--(dp);
\draw[arrow] (eager)--(dp);
\draw[arrow] (dnc)--(dp);
\draw[arrow] (budget)--(dp);
\draw[arrow] (dp)--(select);
\draw[arrow] (select)--(emit);
\draw[arrow] (emit)--(circuit);
\node[draw,dashed,rounded corners,fit=(orders)(atoms)(family)(bennett)(eager)(dnc)(dp)(select),
      inner sep=3mm,label=below:{Pebbling Strategy Composition (PSC)}] {};
\end{tikzpicture}}
  \caption{Overview of PSC. The original and cone orders generate separate atom, interval, and local-realization candidates; fixed-order DPs are queried at the same cap before the outer minimum selects one plan.}
  \label{fig:framework}
\end{figure*}

\section{Background}
\subsection{XAG and AND-DAG representation}
An XAG consists of two-input XOR and AND nodes, with complemented edges representing negations. XOR structure describes affine parity computations, whereas AND nodes identify nonlinear dependencies. Following XAG-based quantum compilation, we derive an AND-DAG for local pebbling while preserving the parity expressions needed to realize the AND controls\cite{meuli2022xor}.

\subsection{Related work}
\label{sec:related}

\paragraph{Reversible simulation and pebbling.}
Bennett established how computation can be removed reversibly and how additional recomputation can reduce storage requirements\cite{bennett1973logical,bennett1989time}. Subsequent work examined reversible simulation and the associated pebble games\cite{knill1995analysis}.
For quantum compilation, Parent et al. study reversible circuit generation under space constraints \cite{parent2015reversible}, while Meuli et al. formulate quantum memory management as SAT-based reversible pebbling\cite{meuli2019reversible}.

\paragraph{Logic-network-based oracle synthesis.}
LUT-based hierarchical reversible synthesis separates network decomposition from the realization of local Boolean functions \cite{soeken2018lut, bhattacharjee2019reversible}. Best-fit mapping and resource-constrained oracle synthesis connect local decomposition decisions to implementation cost\cite{meuli2018best,meuli2020ros}. XAG-based compilation exploits the distinction between affine parity computations and nonlinear AND nodes\cite{meuli2022xor}, and scalable compilation flows implement these ideas in reusable synthesis infrastructure \cite{schmitt2021boolean}.
Soeken et al. also use output-cone traversal and a DFS
topological ordering to reduce additional lines in hierarchical reversible
synthesis~\cite{soeken2018lut}. 

\paragraph{Divide-and-conquer and local strategy selection.}
Zhang et al. recursively divide pebbling instances using checkpoint sets and switch sufficiently small subproblems to eager cleanup\cite{zhang2025divide}. Their synthesis flow also studies combinations of mapping procedures. PSC optimizes interval covers and local realizations under a common total-qubit cap, using separate resource costs for forward execution and cleanup.

\paragraph{Automatic and modular uncomputation.}
Unqomp synthesizes uncomputation automatically, and Reqomp explores space-constrained uncomputation \cite{paradis2021unqomp,paradis2024reqomp}. SQUARE addresses ancilla reuse in modular programs through cost-aware uncomputation \cite{ding2020square}.

\section{Problem formulation}
\label{sec:problem}

Let $G$ be a fixed XOR--AND graph (XAG) representing a Boolean function $f:\{0,1\}^{N_{\mathrm{in}}}\rightarrow\{0,1\}^{N_{\mathrm{out}}}$. The graph structure and Boolean function are fixed, but its topological node order may vary. Let $\mathcal O(G)$ be a finite set of valid
topological orders and let $G_o$ be the
functionally equivalent ordered XAG associated
with $o\in\mathcal O(G)$. Reordering changes node identifiers
and scheduling structure but preserves the represented function. The implementation is required to be a clean reversible XOR oracle satisfying
\begin{equation}
 |x\rangle|y\rangle|0^w\rangle
 \longmapsto
 |x\rangle|y\oplus f(x)\rangle|0^w\rangle
 \label{eq:psc-contract}
\end{equation}
for every input $x$ and every initial
output value $y$.
Here, $w$ denotes the number of work
qubits, all of which must be restored
to zero.
For a synthesized circuit $C$, let $Q(C)$ denote the peak qubit count, including both input and output registers, and let $T(C)$ denote its Toffoli count in this paper. A total-qubit cap $B$ leaves the work-qubit budget
\begin{equation}
 W=B-N_{\mathrm{in}}-N_{\mathrm{out}}.
 \label{eq:psc-work-budget}
\end{equation}

Under this cap, PSC minimizes $T(C)$ among the circuits generated from its order-specific interval and local-strategy candidates that satisfy $Q(C)\le B$.

\section{Our framework}
Figure~\ref{fig:framework} shows the two-level synthesis flow. PSC generates a small deterministic portfolio of ordered XAGs. Each ordered XAG independently induces its atoms, interval family, and measured local realizations. A fixed-budget DP solves each resulting candidate set, and an outer selector returns the best feasible order-specific plan.

\subsection{Order-conditioned candidate generation}
\label{sec:order-portfolio}

The implementation uses the fixed order set
\begin{equation}
 \mathcal O(G)=\{\textsc{Original},\textsc{Cone}\}.
\end{equation}
\textsc{Original} preserves the node order stored in the input XAG. \textsc{Cone} visits primary outputs in their stored order, performs a duplicate-free depth-first traversal of each output cone, and appends a node after its fanins.

For each $o\in\mathcal O(G)$, PSC builds an independent fixed-order cost oracle. Let $F_o(B)$ be that oracle's minimum Toffoli count at total-qubit cap $B$, or $+\infty$ if it is infeasible. The outer selector returns
\begin{equation}
 F_{\mathcal O}(B)=\min_{o\in\mathcal O(G)}F_o(B),
 \label{eq:order-portfolio}
\end{equation}
and the corresponding ordered XAG and the PSC plan.
The selector minimizes Toffoli count, breaking
ties by work-qubit peak and then by order index.
For each ordered XAG $G_o$, we decompose $G_o$ into a sequence of $n$ one-AND atoms, each containing exactly one AND node. XOR operations represent linear computations, whereas AND nodes represent nonlinear computations and constitute the basic units for pebbling decisions and Toffoli cost accounting. For each XOR-only run between two consecutive AND nodes, the atom boundary is placed at the node cut with the minimum crossing-frontier width. Here, the crossing-frontier width is the number of internal values produced before the cut and consumed at or after it.

After fixing the atoms, we recursively construct a laminar interval family.
For a nonsingleton interval $[i,j)$ of length $L$, let $d=\lceil L/3\rceil$. Among the atom boundaries $k\in[i+d,j-d]$, we choose one with minimum crossing-frontier width and break ties by selecting the rightmost boundary.

\begin{figure}[H]
  \centering
  \resizebox{\columnwidth}{!}{\begin{tikzpicture}[
  font=\small, >=Latex,
  atom/.style={draw,minimum width=7.2mm,minimum height=6mm,fill=gray!8},
  plan/.style={draw,rounded corners,minimum height=8mm,align=center,font=\footnotesize},
  bennett/.style={plan,fill=purple!10,draw=purple!70!black},
  dnc/.style={plan,fill=green!10,draw=green!55!black},
  eager/.style={plan,fill=orange!15,draw=orange!85!black},
  copy/.style={plan,fill=purple!10,draw=purple!70!black},
  flow/.style={->,thick},
  rowlabel/.style={anchor=east,font=\small\bfseries}
]

\node[rowlabel] at (-0.55,0) {ordered atoms};
\foreach \i in {0,...,7} {
  \node[atom] (a\i) at (0.76*\i,0) {$a_{\i}$};
}
\draw[decorate,decoration={brace,amplitude=4pt},thick]
  (-0.35,0.39) -- (5.67,0.39)
  node[midway,yshift=8pt,font=\footnotesize] {one AND per atom};

\node[rowlabel] at (-0.55,-1.35) {candidate plans};
\path[dnc]     (-0.35,-1.70) rectangle (1.90,-1.00);
\path[eager]   (1.90,-1.70) rectangle (4.15,-1.00);
\path[bennett] (4.15,-1.70) rectangle (5.65,-1.00);
\node[font=\scriptsize,align=center] at (0.775,-1.35) {D\&C\\$[0,3)$};
\node[font=\scriptsize,align=center] at (3.025,-1.35) {eager\\$[3,6)$};
\node[font=\scriptsize,align=center] at (4.90,-1.35) {Bennett\\$[6,8)$};

\path[bennett] (-0.35,-2.70) rectangle (1.15,-2.00);
\path[dnc]     (1.15,-2.70) rectangle (4.15,-2.00);
\path[bennett] (4.15,-2.70) rectangle (5.65,-2.00);
\node[font=\scriptsize,align=center] at (0.40,-2.35) {Bennett\\$[0,2)$};
\node[font=\scriptsize,align=center] at (2.65,-2.35) {D\&C $[2,6)$};
\node[font=\scriptsize,align=center] at (4.90,-2.35) {Bennett\\$[6,8)$};

\path[dnc]     (-0.35,-3.70) rectangle (1.15,-3.00);
\path[dnc]     (1.15,-3.70) rectangle (2.65,-3.00);
\path[bennett] (2.65,-3.70) rectangle (5.65,-3.00);
\node[font=\scriptsize,align=center] at (0.40,-3.35) {D\&C\\$[0,2)$};
\node[font=\scriptsize,align=center] at (1.90,-3.35) {D\&C\\$[2,4)$};
\node[font=\scriptsize,align=center] at (4.15,-3.35) {Bennett $[4,8)$};

\draw[black,very thick,rounded corners=3pt]
  (-0.43,-1.78) rectangle (5.73,-0.92);
\node[anchor=south,font=\footnotesize] at (2.65,-0.92) {selected by DP};

\node[rowlabel] at (-0.55,-4.85) {selected plan};
\path[dnc]     (-0.35,-5.20) rectangle (1.90,-4.50);
\path[eager]   (1.90,-5.20) rectangle (4.15,-4.50);
\path[bennett] (4.15,-5.20) rectangle (5.65,-4.50);
\node[font=\scriptsize,align=center] at (0.775,-4.85) {D\&C\\$[0,3)$};
\node[font=\scriptsize,align=center] at (3.025,-4.85) {eager\\$[3,6)$};
\node[font=\scriptsize,align=center] at (4.90,-4.85) {Bennett\\$[6,8)$};

\node[rowlabel] at (-0.55,-6.50) {clean execution};
\path[dnc]     (-0.30,-6.40) rectangle (0.95,-5.70);
\path[eager]   (1.20,-6.40) rectangle (2.45,-5.70);
\path[bennett] (2.70,-6.40) rectangle (3.95,-5.70);
\path[copy]    (4.20,-6.40) rectangle (5.45,-5.70);
\node at (0.325,-6.05) {$C_{\mathrm D}$};
\node at (1.825,-6.05) {$C_{\mathrm E}$};
\node at (3.325,-6.05) {$C_{\mathrm B}$};
\node[font=\footnotesize] at (4.825,-6.05) {copy $y$};
\foreach \xa/\xb in {0.95/1.20,2.45/2.70,3.95/4.20} {
  \draw[flow] (\xa,-6.05) -- (\xb,-6.05);
}
\path[bennett] (4.20,-7.30) rectangle (5.45,-6.60);
\path[eager]   (2.70,-7.30) rectangle (3.95,-6.60);
\path[dnc]     (1.20,-7.30) rectangle (2.45,-6.60);
\node[font=\scriptsize] at (4.825,-6.95) {$C_{\mathrm B}^{\mathrm{clean}}$};
\node[font=\scriptsize] at (3.325,-6.95) {$C_{\mathrm E}^{\mathrm{clean}}$};
\node[font=\scriptsize] at (1.825,-6.95) {$C_{\mathrm D}^{\mathrm{clean}}$};
\draw[flow] (5.45,-6.05) -- (5.70,-6.05) |- (5.45,-6.95);
\draw[flow] (4.20,-6.95) -- (3.95,-6.95);
\draw[flow] (2.70,-6.95) -- (2.45,-6.95);
\node[below,font=\scriptsize] at (1.825,-7.30)
  {all work ancillas restored to $|0\cdots0\rangle$};

\end{tikzpicture}}
  \caption{Toy interval cover. The selected plan runs D\&C, eager cleanup, and Bennett forward, then cleans the blocks in reverse order.}
  \label{fig:toy-example}
\end{figure}
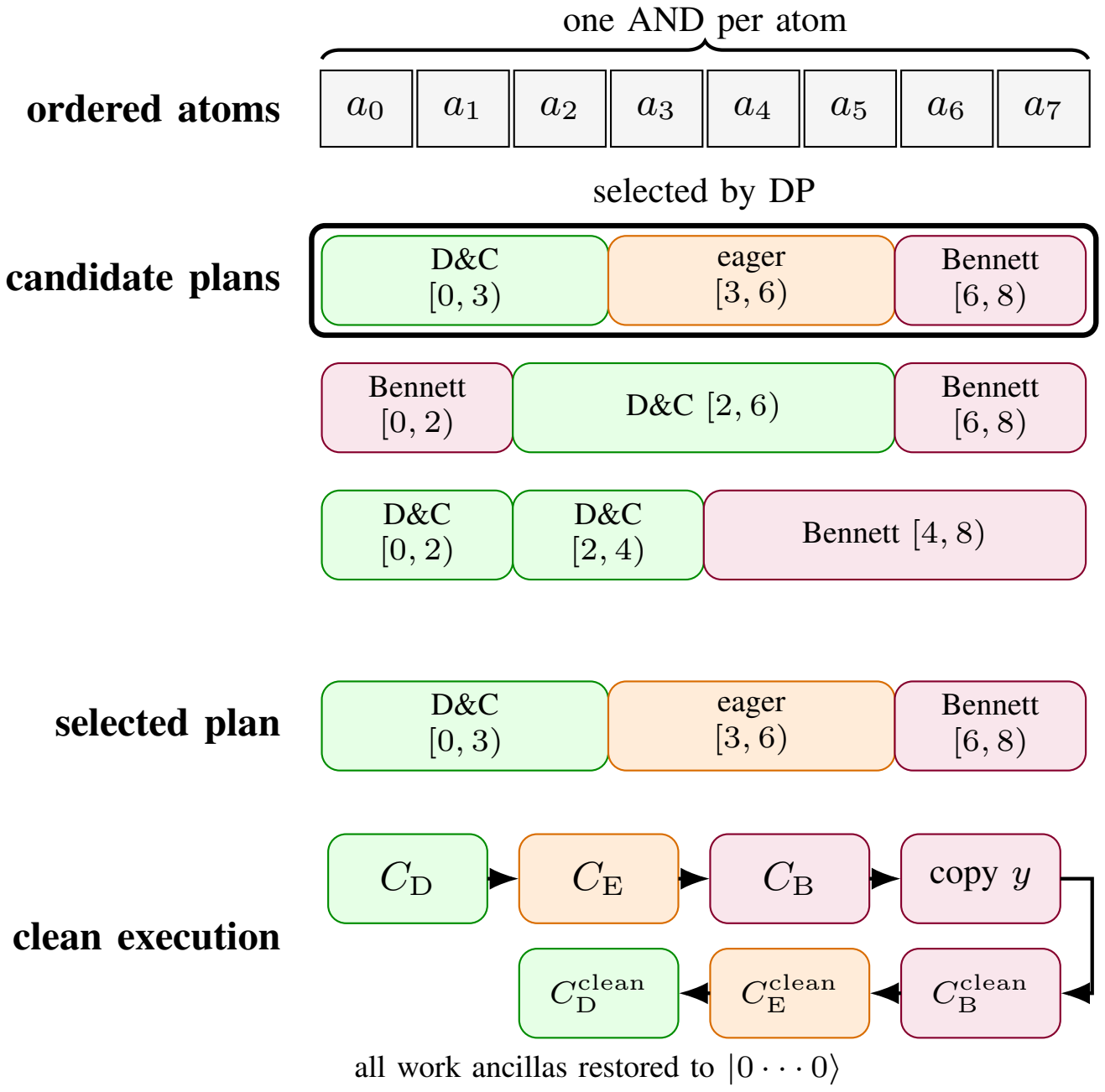

Figure~\ref{fig:toy-example} gives an eight-atom example. The selected cover uses D\&C on $[0,3)$, eager cleanup on $[3,6)$, and Bennett on $[6,8)$. Thus interval scale and local strategy are chosen together. Forward execution runs left to right; cleanup runs right to left so that each block still has the earlier frontier values it needs.

\subsection{Local interfaces and resource signatures}
\label{sec:signatures}

For a candidate interval $I$, let $E_I$ be the set of internal XAG values produced in $I$ that are consumed by internal nodes after $I$. Let $J_I$ be the set of primary-output indices whose drivers belong to $I$. The computation within $I$ may use primary inputs and values produced before $I$. Values used only as final outputs are not exported.

Let $s\in\{\textsc{Bennett},\textsc{D\&C},\textsc{Eager}\}$ denote the local strategy assigned to a candidate interval $I$.  A realization $(I,s)$ consists of a forward circuit and a cleanup circuit, both implementing clean local XOR transformations.
The forward circuit computes the exported values $E_I$ into fresh frontier lines and XORs the outputs indexed by $J_I$ into their designated targets. The forward circuit restores its external inputs and local scratch. The cleanup circuit clears $E_I$.

We assign the signature
\begin{equation}
 c(I,s)=(a_{I,s},f_{I,s},r_{I,s},t_{I,s}),
 \label{eq:psc-signature}
\end{equation}
where $a_{I,s}=|E_I|$ is the number of exported lines, $f_{I,s}$, $r_{I,s}$, $t_{I,s}$ are the additional forward, cleanup scratch peaks, and the sum of their Toffoli counts, respectively.
The scratch counts exclude primary inputs, primary outputs, and the exported lines already counted by $a_{I,s}$.

For a selected plan $\pi=((I_1,s_1),\ldots,(I_m,s_m))$, index the blocks in forward execution order by $\ell\in\{1,\ldots,m\}$. Write the signature of block
$(I_\ell,s_\ell)$ as $(a_\ell,f_\ell,r_\ell,t_\ell)$ and define
\begin{equation}
 K_\ell=\sum_{h=1}^{\ell}a_h,\qquad K_0=0.
 \label{eq:psc-retained}
\end{equation}
During forward execution, block $\ell$ writes its $a_\ell$ exported values to fresh lines. These lines remain allocated until the block is cleaned during the reverse pass.

When block $\ell$ executes forward, $K_\ell$ exported lines are allocated. When it executes in cleanup, the exports of all later blocks have already been freed, so the same $K_\ell$ lines remain. Consequently,
\begin{align}
 P(\pi)&=\max_{1\le\ell\le m}
       \left\{K_\ell+\max(f_\ell,r_\ell)\right\},
       \label{eq:psc-peak}\\
 Q(C_\pi)&=N_{\mathrm{in}}+N_{\mathrm{out}}+P(\pi),\\
 T(C_\pi)&=\sum_{\ell=1}^{m}t_\ell.
       \label{eq:psc-cost}
\end{align}

\begin{figure}[!t]
  \centering
  \begin{tikzpicture}[
  font=\footnotesize,
  >=Latex,
  block/.style={draw,rounded corners,minimum width=34mm,minimum height=13mm,
                align=center,fill=blue!5,draw=blue!60!black},
  boundary/.style={draw,rounded corners,minimum width=34mm,minimum height=10mm,
                   align=center,fill=gray!7,draw=gray!65},
  flow/.style={->,thick},
  retained/.style={->,very thick,blue!70!black},
  note/.style={font=\scriptsize,align=center},
  sig/.style={draw,rounded corners,fill=gray!8,align=left,inner sep=2mm}
]

\node[boundary] (before) at (0,0)
  {available inputs\\$K$ retained exports};
\node[block] (current) at (0,-1.8)
  {interval realization $(I,s)$};
\node[boundary] (after) at (0,-3.6)
  {later intervals\\$K+a$ retained exports};

\draw[flow] (before) -- (current)
  node[midway,right=3pt,note] {read inputs};
\draw[retained] (current) -- (after)
  node[midway,right=3pt,note,text=blue!70!black]
  {$a=|E_I|$ new exports};

\draw[decorate,decoration={brace,amplitude=4pt},thick]
  (2.05,-1.15) -- (2.05,-2.45)
  node[midway,right=5pt,note,text width=25mm]
  {$f$: forward scratch peak};

\node[sig,anchor=north] at (0,-4.55) {
  $c(I,s)=(a,f,r,t)$\\[1mm]
  $r$: cleanup scratch peak\\
  $t$: forward + cleanup Toffoli cost
};

\end{tikzpicture}
  \caption{Resource signature of a local realization. A transition retains
  $a=|E_I|$ new exports, changing the DP count from $K$ to $K+a$.}
  \label{fig:resource-signature}
\end{figure}
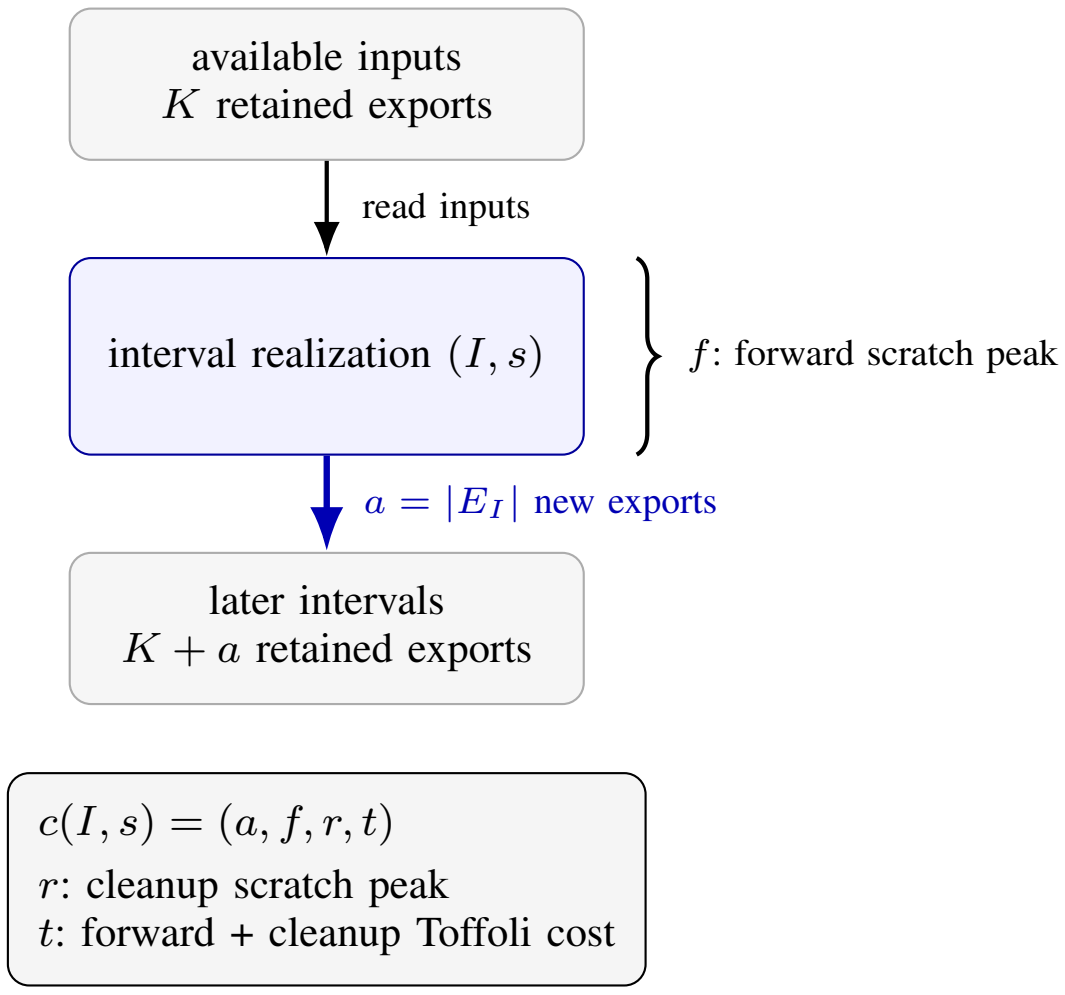

\subsection{Fixed-budget dynamic programming}
\label{sec:dp}

Let $W$ be the corresponding work-qubit budget from~\eqref{eq:psc-work-budget}. Let $D[i,K]$ be the minimum accumulated Toffoli cost among feasible covers of $[0,i)$ retaining $K$ exported lines.
Initialize $D[0,0]=0$ and all other entries to $+\infty$. A candidate $(I=[i,j),s)$ with signature $(a,f,r,t)$ permits the relaxation
\begin{equation}
 \begin{aligned}
 D[j,K+a]&\leftarrow \min\{D[j,K+a],D[i,K]+t\},\\
 &\hspace{-10mm}\text{if }K+a+\max(f,r)\le W.
 \end{aligned}
 \label{eq:psc-dp}
\end{equation}
The optimum is $\min_K D[n,K]$.

Algorithm~\ref{alg:psc} gives the fixed-order PSC subproblem
solved independently for every $G_o$.  Equation~\eqref{eq:order-portfolio} performs the outer order selection before the chosen plan is lowered. The two frontier-guided operations occur at different granularities: atomization chooses a node cut inside every XOR-only run, whereas the laminar construction chooses only among the resulting atom boundaries.

\begin{algorithm}[H]
  \caption{Fixed-order PSC candidate solver under a total-qubit cap}
  \label{alg:psc}
  \scriptsize
  \begin{algorithmic}[1]
    \Require Ordered XAG $G_o$; total-qubit cap $B$
    \Ensure Minimum-Toffoli generated plan, or \textsc{Infeasible}
    \State $\mathcal{S}\gets\{\textsc{Bennett},\textsc{D\&C},\textsc{Eager}\}$
    \State $W\gets B-N_{\mathrm{in}}-N_{\mathrm{out}}$
    \State $A\gets\Call{OneAndAtoms}{G_o}$
    \State $\omega[0\ldots |A|]\gets\Call{AtomBoundaryWidths}{G_o,A}$
    \State $\mathcal{I}\gets\Call{LaminarFamily}{A,\omega}$
    \State $\mathcal{M}\gets\emptyset$
    \ForAll{$I=[i,j)\in\mathcal{I}$ and $s\in\mathcal{S}$}
      \State $(a,f,r,t)\gets\Call{Measure}{G_o,I,s}$
      \State $\mathcal{M}\gets\mathcal{M}\cup\{(i,j,s,a,f,r,t)\}$
    \EndFor
    \State $D[0,0]\gets0$; all other entries are $+\infty$
    \For{$i\gets0$ to $|A|-1$}
      \ForAll{finite $D[i,K]$ and $(i,j,s,a,f,r,t)\in\mathcal{M}$}
        \State $K'\gets K+a$
        \If{$K'+\max(f,r)\le W$}
          \State \Call{Relax}{$D[j,K'],D[i,K]+t$}; record predecessor
        \EndIf
      \EndFor
    \EndFor
    \If{no state $D[|A|,K]$ is reachable}
      \State \Return \textsc{Infeasible}
    \EndIf
    \State $\pi^*\gets\Call{Backtrack}{\arg\min_K D[|A|,K]}$
    \State \Return $\pi^*$
  \end{algorithmic}
\end{algorithm}

\subsection{Correctness of block composition}
Assume that every local realization satisfies the interface in Section~\ref{sec:signatures}. By induction over the forward order, each block has access to its required primary inputs and earlier exports, preserves them, and restores its local scratch to zero. Each primary-output target is updated exactly once by the block containing its driver. During cleanup, the inputs required by each block remain available because exports from earlier blocks have not yet been cleared. Induction over the reverse order then shows that all exported lines are cleared without modifying the outputs, yielding
\eqref{eq:psc-contract}.

\section{Experiments}
\label{sec:experimental-protocol}

We evaluate eleven ISCAS85 and thirteen
EPFL benchmark circuits~\cite{
brglez1989neutral,amaru2015epfl,
santoshsmalagi_benchmarks,epfl_benchmarks}.

We compare PSC with three 
whole-network strategies: Bennett, D\&C,
and eager cleanup. All three baselines use
the original topological order, whereas PSC
selects between the original and cone orders.

Bennett and eager cleanup each provide a
single operating point, while D\&C is
evaluated over its parameter configurations.
At each total-qubit cap, PSC is compared
with the best feasible result among the
three strategies.

\section{Results}

\subsection{Measured qubit--Toffoli frontiers}

\begin{figure*}[p]
  \centering
  \includegraphics[width=0.85\textwidth]{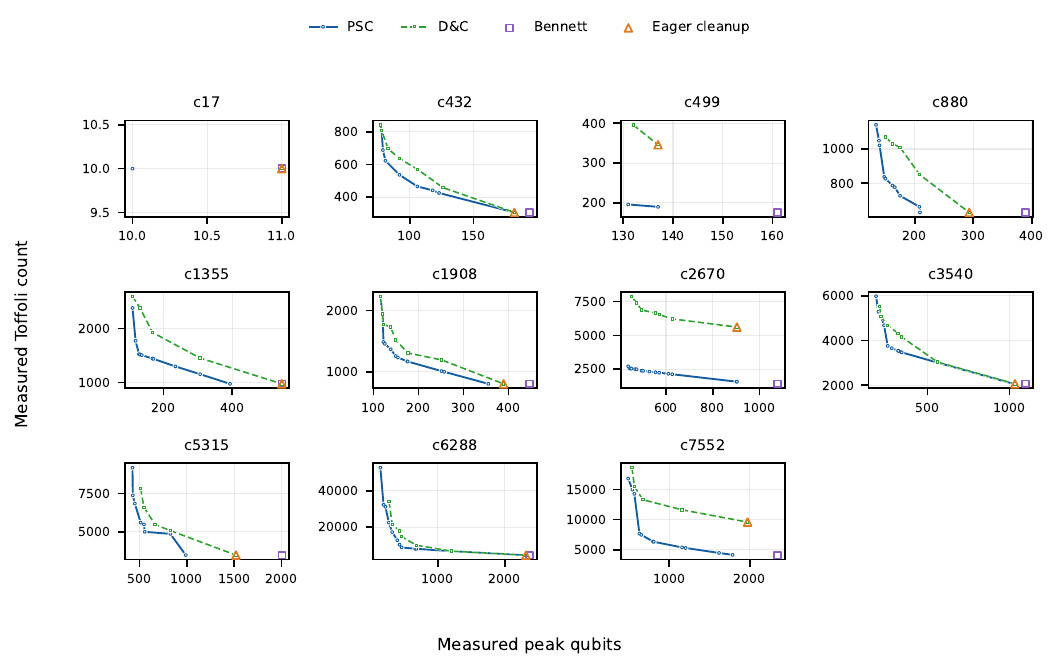}
  \caption{Measured qubit--Toffoli operating points for ISCAS85 benchmarks.}
  \label{fig:pareto-iscas85}

  \vspace{\floatsep}
  \includegraphics[width=0.85\textwidth]{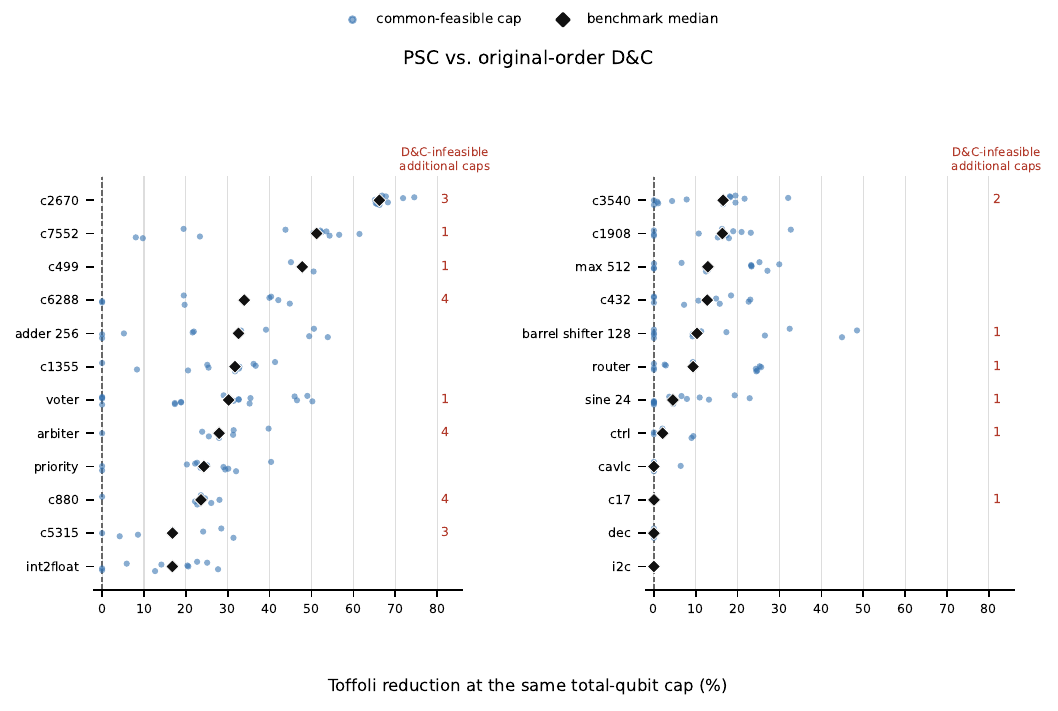}
  \caption{Pointwise Toffoli reduction of PSC relative to the best feasible whole-network
strategy among Bennett, D\&C, and eager cleanup at identical requested total-qubit caps. Blue points represent the 225 caps where
PSC and at least one stand-alone strategy
are feasible. Black diamonds are per-benchmark medians. The red number at the right of a benchmark is the number of additional caps where PSC is feasible but all three strategies are infeasible.}
\label{fig:reduction-original-dnc}
\end{figure*}

\begin{figure*}[p]
  \centering
  \includegraphics[width=\textwidth]{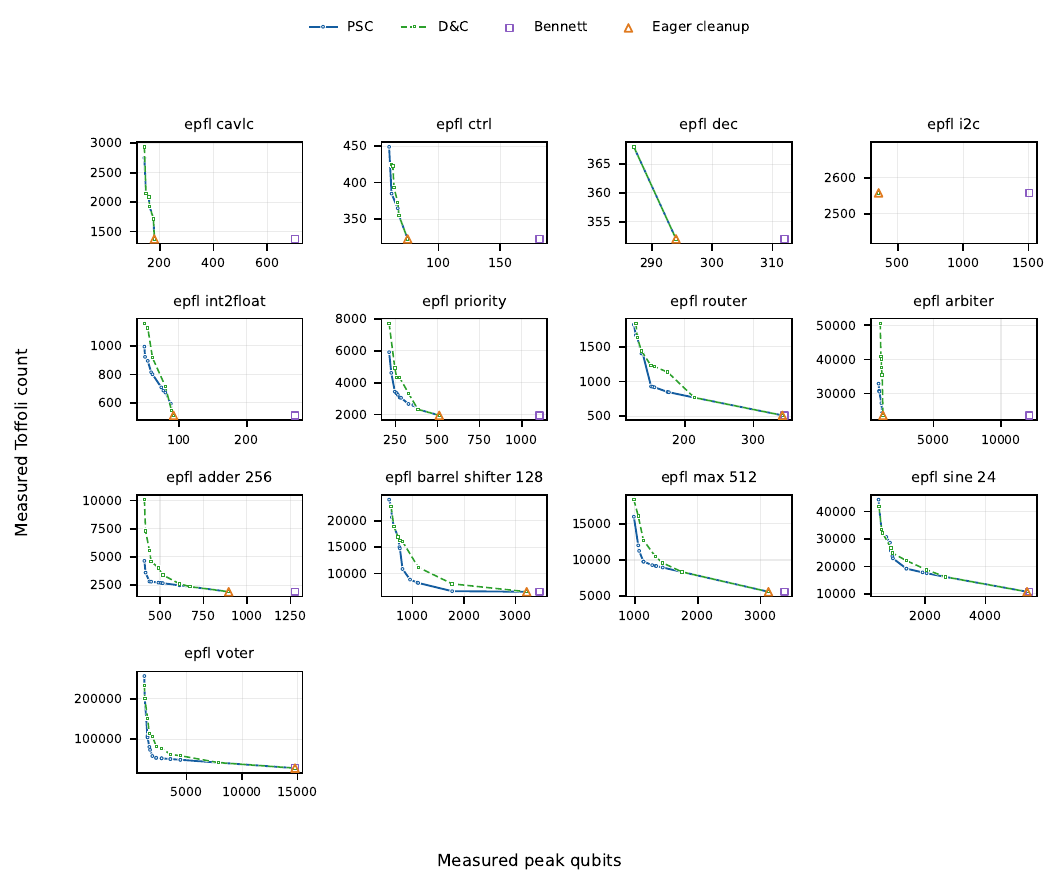}
  \caption{Measured qubit--Toffoli operating points for EPFL benchmarks.}
  \label{fig:pareto-epfl}
\end{figure*}

Figures~\ref{fig:pareto-iscas85} and
\ref{fig:pareto-epfl} show qubit--Toffoli
operating points for the ISCAS85 and EPFL
benchmarks, respectively. PSC selects the
minimum-Toffoli feasible plan from its two
order-specific candidate sets.

Across the sampled total-qubit caps, PSC
achieves Toffoli counts no greater than
the best feasible whole-network strategy
among Bennett, D\&C, and eager cleanup.

Figure~\ref{fig:reduction-original-dnc}
shows the Toffoli reduction relative to
this best stand-alone baseline.
At the 225 caps where both PSC and at least
one stand-alone strategy are feasible,
PSC reduces Toffoli count at 174 caps
and ties at 51. At 28 additional caps,
PSC is feasible while all three strategies are infeasible.

\subsection{Which local strategies were selected?}

\begin{figure*}[p]
  \centering
  \begin{minipage}[t]{0.485\textwidth}
    \centering
    \includegraphics[width=\linewidth]{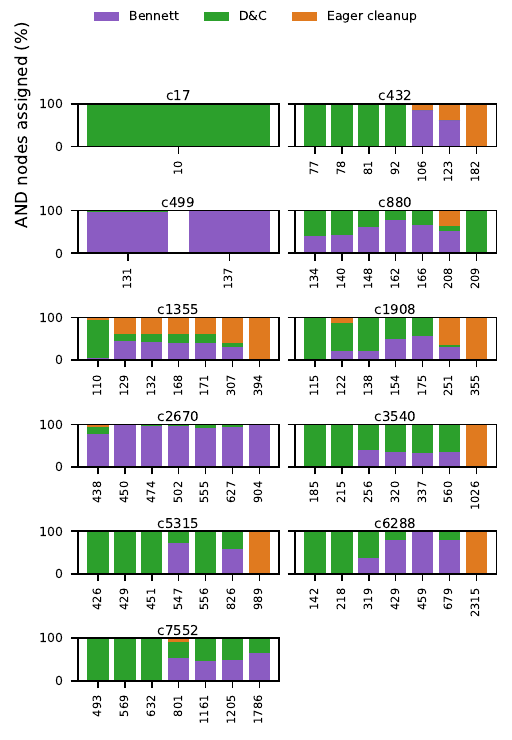}
    \vspace{-1mm}
    \centerline{\small (a) ISCAS85}
  \end{minipage}\hfill
  \begin{minipage}[t]{0.485\textwidth}
    \centering
    \includegraphics[width=\linewidth]{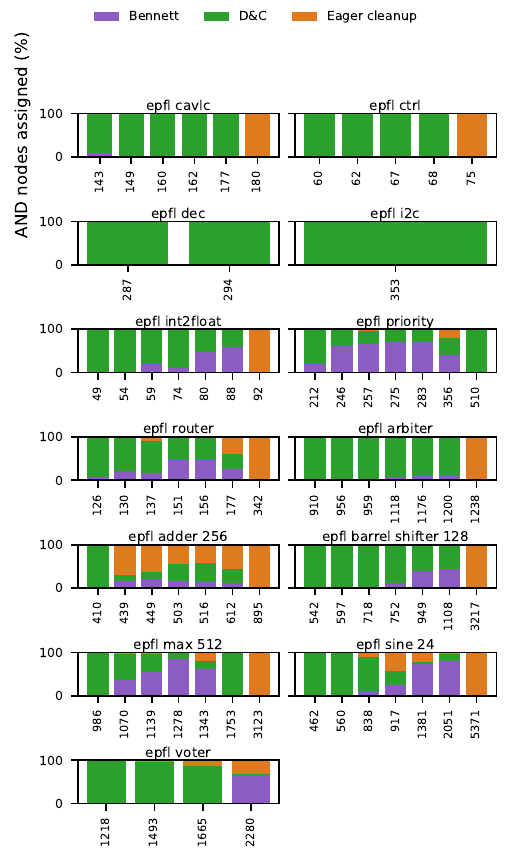}
    \vspace{-1mm}
    \centerline{\small (b) EPFL}
  \end{minipage}
  \caption{Bennett, D\&C, and eager cleanup shares across measured PSC Pareto
  points. Bars are indexed by measured peak qubits; up to seven points spanning
  each measured frontier are shown. Shares are weighted by assigned AND nodes.}
  \label{fig:composition-iscas85}
\end{figure*}

Figure~\ref{fig:composition-iscas85} reports AND-weighted
strategy shares at 140 sampled PSC frontier points.  PSC uses Bennett, D\&C, and eager cleanup together in 33 plans spanning 12 of the 24 benchmarks. In total, 79 plans spanning 20 benchmarks use at least two strategies.

\section{Conclusion}

We presented Pebbling Strategy Composition
(PSC), a framework for reversible
synthesis that combines topological-order
selection with composition
of local pebbling strategies.

For each candidate order, PSC constructs
a laminar interval family and uses a
fixed-budget dynamic program to select
feasible local realizations under a 
total-qubit cap. The optimization is exact
within the generated candidate families.

Across 24 ISCAS85 and EPFL benchmarks and
253 sampled total-qubit caps, PSC reduces Toffoli count relative to
the best feasible whole-network strategy
among Bennett, D\&C, and eager cleanup at
174 of the 225 jointly feasible coordinates
and provides feasible realizations at
28 additional coordinates.

These results demonstrate that extending
the candidate space through order selection
and local strategy composition can improve
qubit--Toffoli trade-offs.

\section{Acknowledgement}
I thank Patrick Rall and Priyanka Mukhopadhyay for fruitful discussions.

\clearpage
\bibliographystyle{IEEEtran}
\balance
\bibliography{psc}

\newpage

\end{document}